\documentclass[11pt,a4paper]{article}
\usepackage[T1]{fontenc}
\usepackage{lmodern,amsmath,amssymb,amsthm,booktabs,microtype}
\usepackage[margin=24mm,top=22mm,bottom=24mm]{geometry}
\usepackage[hidelinks]{hyperref}
\hypersetup{pdftitle={An Algorithm for Fair and Pareto Optimal Public Decisions},pdfauthor={Ido Kahana}}
\newcounter{algorithm}
\newcounter{algline}
\newcommand{\algline}[2]{\par\noindent\refstepcounter{algline}\label{line:#1}%
\makebox[2em][r]{\small\thealgline\quad}#2\strut}
\newtheorem{theorem}{Theorem}
\newtheorem{proposition}{Proposition}
\newtheorem{lemma}{Lemma}
\newtheorem{claim}{Claim}
\newtheoremstyle{named}{6pt}{6pt}{\normalfont}{}{\bfseries}{.}{.5em}%
  {\thmname{#1}\thmnumber{ #2}\thmnote{. #3}}
\theoremstyle{named}
\newtheorem{definition}{Definition}
\newtheorem{example}{Example}
\theoremstyle{remark}
\newtheorem*{remark}{Remark}

\newcounter{proofstep}
\newcounter{proofblock}

\newcommand{\restart}{\stepcounter{proofblock}\setcounter{proofstep}{0}}
\newcommand{\step}[1]{\par\addvspace{7pt}\refstepcounter{proofstep}%
  \noindent\textbf{Step \arabic{proofstep}.}\enspace\textit{#1.}\enspace\ignorespaces}
\newcommand{\Prop}{\mathrm{Prop}}
\newcommand{\RR}{\mathrm{RRS}}
\newcommand{\umax}[1]{u_{\max}^{#1}(i)}
\newcommand{\rankval}[1]{u_{\max}^{(#1)}(i)}
\newcommand{\amax}[1]{a_{\max}^{#1}(i)}
\newcommand{\code}[1]{\texttt{#1}}
\newcommand{\floor}[1]{\left\lfloor #1\right\rfloor}
\title{\vspace{-1.6cm}An Algorithm for Fair and Pareto Optimal\\Public Decisions}
\author{Ido Kahana\\[2pt]\normalsize Ariel University}
\date{}
\begin{document}
\maketitle
\vspace{-1.7em}
\begin{abstract}
We give a deterministic algorithm for public decisions with nonnegative additive utilities. Its output satisfies proportionality up to one issue, round robin share, and Pareto optimality, answering a question of Conitzer, Freeman, and Shah. It computes a target for each player, then scans all outcomes once to find the first one of maximum total utility among those meeting every target. We prove correctness in Lean~4.
\end{abstract}

\section{Introduction}
Suppose a group must choose one alternative on each of several issues. Everyone lives with the same choices, but each player may value different issues most. Each player's total utility is the sum of their utilities from the chosen alternatives.

Conitzer, Freeman, and Shah~\cite[pp.~9--10]{cfs} show that round robin guarantees both round robin share (RRS) and proportionality up to one issue (Prop1). They ask whether both can be achieved together with Pareto optimality (PO). The difficulty is that a Pareto improvement preserves RRS but can destroy Prop1. A player's utility may stay fixed while the gain available from changing one issue falls.

\paragraph{The algorithm.}
We compute a utility target for each player. Meeting it guarantees both fairness properties, regardless of which issues provide the utility. We scan the outcomes in lexicographic order and keep the first outcome of highest total utility among those meeting all targets. Any Pareto improvement would also meet the targets and have higher total utility.

\paragraph{Why the scan succeeds.}
We derive the targets by averaging the gains from changing one issue at a time. The difficulty is meeting all targets at once. For the proof we give players turns to choose issues. On turn $j$, only $j-1$ issues have been resolved, so the owner can still choose one of their top $j$ issues.

We assign turns to one player at a time. A waiting player may value several assignments above their proportional share. We show how the first such assignment limits the value lost to later ones. The algorithm need not construct these turns.

\paragraph{Related work and computation.}
Kahana and Hazon~\cite{kh} settle the Borda case. Garg, Kulkarni, and Murhekar~\cite[Theorem~17 in the full version]{gkm} prove the three guarantees for selecting a fixed number of public goods from a common pool. Here one alternative is chosen on each issue. We adapt the method of Bouveret and Lema\^{i}tre~\cite[Proposition~14]{bl} for turning a partition of ranks into choices. Finding an RRS and PO outcome is already NP-hard~\cite[Corollary~13]{cfs}.

\paragraph{Verification.}
Lean 4.19.0 with mathlib v4.19.0 verifies the target computation and the scan, including ties, for any complete enumeration. We prove separately that each target is the least sufficient one given only the player's issue maxima and the number of players.

\setlength{\parskip}{2pt}
\setlength{\abovedisplayshortskip}{2pt}
\setlength{\belowdisplayshortskip}{4pt}
\setlength{\abovedisplayskip}{6pt}
\setlength{\belowdisplayskip}{6pt}
\setlength{\jot}{3pt}
\newpage
\section{Preliminaries}\label{sec:model}
We follow Conitzer et al.~\cite[Section~2]{cfs}. For integers $k\ge0$ write $[k]=\{1,\ldots,k\}$, with $[0]=\varnothing$.

\begin{definition}[Public decision making]\label{def:pdm}
Let $N=[n]$ be the players and $T=[m]$ the issues, with $n,m\ge1$. Issue $t$ has alternatives $A^t=[k_t]$, $k_t\ge1$. Player $i$ has utilities $u_i^t:A^t\to\mathbb R_{\ge0}$. An outcome $c\in\mathcal C=\prod_{t\in T}A^t$ is a tuple whose entry $c_t$ is the choice on issue $t$. Order tuples lexicographically, comparing the first entry where they differ. Set
\begin{align}
 u_i(c)&=\sum_{t\in T}u_i^t(c_t).\label{eq:model}
\end{align}
\end{definition}
Break ties by least index throughout. A favorite on issue $t$ and its utility for $i$ are
\begin{align}
 \amax{t}&\in\arg\max_{a\in A^t}u_i^t(a),&
 \umax{t}&=u_i^t\bigl(\amax{t}\bigr).\label{eq:max}
\end{align}
Let $\rankval{j}$ be the $j$-th largest maximum for $i$, counting ties. Parentheses indicate ranks. Thus
\begin{align}
 \rankval{1}\ge\cdots\ge\rankval{m},\qquad
 \sum_{j=1}^m\rankval{j}=\sum_{t\in T}\umax{t}.\label{eq:sort}
\end{align}

\begin{definition}[Pareto optimality (PO)]\label{def:po}
Outcome $c$ is PO if no $c'\in\mathcal C$ satisfies $u_i(c')\ge u_i(c)$ for every $i$ with strict inequality for at least one $i$. Such a $c'$ is a Pareto improvement.
\end{definition}
Take $\alpha\in(0,1]$. We omit the factor $\alpha$ and its label at $\alpha=1$, the case studied here.

\begin{definition}[Proportionality (Prop)]\label{def:prop}
Player $i$'s proportional share is
\begin{align}
 \Prop_i&=\frac1n\sum_{t\in T}\umax{t}.\label{eq:share}
\end{align}
An outcome $c$ satisfies $\alpha$-Prop if $u_i(c)\ge\alpha\cdot\Prop_i$ for every $i\in N$.
\end{definition}

\begin{definition}[Proportionality up to one issue (Prop1)]\label{def:propone}
An outcome $c$ satisfies $\alpha$-Prop1 if for every $i\in N$ there exists an issue $t\in T$ such that
\begin{align}
 u_i(c)-u_i^t(c_t)+\umax{t}&\ge\alpha\cdot\Prop_i.\label{eq:prop}
\end{align}
Changing only $c_t$ to $\amax{t}$ gains $\umax{t}-u_i^t(c_t)$. The issue may depend on $i$ and $c$.
\end{definition}

\begin{definition}[Round robin share (RRS)]\label{def:rrs}
Let $p=\floor{m/n}$. Player $i$'s round robin share is
\begin{align}
 \RR_i&=\sum_{k=1}^{p}\rankval{k\cdot n}.\label{eq:rr}
\end{align}
An outcome $c$ satisfies $\alpha$-RRS if $u_i(c)\ge\alpha\cdot\RR_i$ for every $i\in N$. Empty sums are zero.
\end{definition}

Group the sorted ranks into consecutive blocks of size $n$. Each full block contributes at least $n$ times its last value. By \eqref{eq:sort}, \eqref{eq:rr}, \eqref{eq:share} and nonnegativity,
\begin{align}
 n\RR_i&\le\sum_{t\in T}\umax{t}=n\Prop_i,\qquad\text{so }\RR_i\le\Prop_i.\label{eq:order}
\end{align}
For $n=1$ favorites attain both shares. If all maxima vanish, both shares are zero. If $m<n$, then $p=0$ and $\Prop_i\le(m/n)\rankval{1}\le\rankval{1}$, so a top issue suffices.

\begin{example}[A Pareto improvement can destroy Prop1]\label{ex:loss}
Issue one offers utility pairs $(6,0),(0,6),(4,4)$ and four others offer $(2,0),(0,2)$ each. Both players have $\Prop_i=14/2=7$ and $\RR_i=2+2=4$ by \eqref{eq:share} and \eqref{eq:rr}.

Choose $(0,6)$ and split the rest evenly. Totals $(4,10)$ meet RRS and Prop1 since player 1 can reach $10$ on changing issue one. Choosing $(4,4)$ and giving player 2 the rest improves totals to $(4,12)$. Player 1 can gain only $6-4=2$ on issue one and $2-0=2$ elsewhere. Thus $4+2=6<7$.
\end{example}

\setlength{\parskip}{2pt}
\setlength{\jot}{3pt}
\newpage
\section{A sufficient utility target}\label{sec:target}
Fix a player $i$. For $h\in[m]$, try a favorite on each of the top $h$ issues, one issue at a time. The $h$ resulting totals count the original utility $h$ times. In total we subtract the current utility on those issues once, losing at most one copy of the original utility, and add the $h$ maxima. This explains the factor $h-1$ in the following test.

\begin{definition}[Utility target]\label{def:target}
For a set $B\subseteq[m]$ of ranks, write
\begin{align}
 V_i(B)&=\sum_{j\in B}\rankval{j},&
 V_i([m])&=\sum_{t\in T}\umax{t}=n\Prop_i\ge\Prop_i,\label{eq:values}
\end{align}
by \eqref{eq:sort} and \eqref{eq:share}. A prefix of length $h$ consists of ranks $[h]$. The target $\tau_i$ is the least $\lambda\ge\RR_i$ for which some prefix of length $h\in[m]$ passes the test
\begin{align}
 V_i([h])+(h-1)\lambda&\ge h\Prop_i.\label{eq:target}
\end{align}
\end{definition}

\noindent\textit{Computing the target.}
If $\rankval{1}\ge\Prop_i$, length one passes \eqref{eq:target} for every $\lambda$, so $\tau_i=\RR_i$. Otherwise $m\ge2$ by \eqref{eq:values}. For each $h\ge2$, subtract $V_i([h])$ in \eqref{eq:target} and divide by $h-1>0$. One successful prefix suffices. Take the minimum of the bounds, then raise it to $\RR_i$ if necessary.
\begin{align}
 \tau_i&=\max\left\{\RR_i,\min_{2\le h\le m}
 \frac{h\Prop_i-V_i([h])}{h-1}\right\}.\label{eq:cut}
\end{align}
In either case $\lambda=\Prop_i$ meets RRS by \eqref{eq:order} and passes \eqref{eq:target} at $h=m$ by \eqref{eq:values}. Thus the target exists. Its gap from the proportional share is nonnegative,
\begin{align}
 0\le\RR_i\le\tau_i\le\Prop_i,\qquad \delta_i=\Prop_i-\tau_i\ge0.\label{eq:range}
\end{align}

\begin{lemma}\label{lem:target}
If $u_i(c)\ge\tau_i$, then $c$ satisfies both Prop1 and RRS for player $i$.
\end{lemma}
\begin{proof}
Try changing each top issue separately. One change gives at least the average gain.

\restart
\step{Bound the sum of the gains}
RRS follows from \eqref{eq:range}. For any $h\in[m]$, let $H$ contain exactly the top $h$ issues for $i$. Their maxima sum to $V_i([h])$ by \eqref{eq:values}. Their current utilities sum to at most $u_i(c)$ by \eqref{eq:model} and nonnegativity. Thus
\begin{align}
 \sum_{t\in H}\bigl(\umax{t}-u_i^t(c_t)\bigr)
 &= V_i([h])-\sum_{t\in H}u_i^t(c_t)\ge V_i([h])-u_i(c).\label{eq:gains}
\end{align}

\step{Choose one issue}
Now choose $h$ passing \eqref{eq:target} at $\tau_i$. Divide \eqref{eq:gains} by $h>0$ and choose an issue $t\in H$ with largest gain. The largest gain is at least the average. Add it to the original utility and use $h-1\ge0$, $u_i(c)\ge\tau_i$ and \eqref{eq:target} to obtain
\begin{align*}
 u_i(c)-u_i^t(c_t)+\umax{t}
 &\ge u_i(c)+\frac{V_i([h])-u_i(c)}{h}\\
 &=\frac{(h-1)u_i(c)+V_i([h])}{h}\\
 &\ge\frac{(h-1)\tau_i+V_i([h])}{h}\ge\Prop_i.
\end{align*}
Thus $t$ witnesses Prop1 in \eqref{eq:prop}. No other choice has to change.
\end{proof}

\begin{example}\label{ex:target}
For three players A, B and C with the same sorted maxima below, \eqref{eq:share} and \eqref{eq:rr} give $\Prop_i=105/3=35$ and $\RR_i=15+6=21$. Since the top value is $21<35$, use \eqref{eq:cut}.
\par\smallskip\begingroup\centering
\small
\begin{tabular}{@{}lrrrrrrrr@{}}
\toprule
Rank $h$ &1&2&3&4&5&6&7&8\\
\midrule
Maximum &21&21&15&15&15&6&6&6\\
$V_i([h])$ &21&42&57&72&87&93&99&105\\
Ratio &---&28&24&$68/3$&$\mathbf{22}$&$117/5$&$73/3$&25\\
\bottomrule
\end{tabular}
\par\endgroup\smallskip
Thus $\tau_i=\max\{21,(5\cdot35-87)/4\}=22$.
\end{example}
\newpage
\section{The algorithm}\label{sec:algorithm}
Call an outcome \emph{eligible} if it meets every player's target. Its \emph{welfare} is the sum of all players' utilities. Thus the eligible set and the welfare function are
\begin{align}
 \mathcal F &= \{c\in\mathcal C : u_i(c)\ge\tau_i\text{ for every }i\in N\},\label{eq:feasible}\\
 W(c)&=\sum_{i\in N}u_i(c).\label{eq:welfare}
\end{align}
We can check membership in \eqref{eq:feasible} one outcome at a time. Write $c^*$ for the best eligible tuple so far and $\bot$ if there is none.

\par\medskip\hrule\smallskip
\refstepcounter{algorithm}\label{alg:main}
\noindent\textbf{Algorithm \thealgorithm.\enspace Welfare maximization subject to utility targets}
\par\smallskip\hrule\smallskip
\noindent\textbf{Input.} Players, issues, alternatives and utility tables as in Definition~\ref{def:pdm}.\\
\textbf{Output.} The first eligible outcome of maximum welfare in lexicographic order.
\par\smallskip
\algline{1}{\textbf{for each} player $i\in N$ \textbf{do}}
\algline{2}{\quad Compute the maxima in \eqref{eq:max}, sort them as in \eqref{eq:sort}, and form their prefix sums.}
\algline{3}{\quad Compute $\Prop_i$ by \eqref{eq:share} and $\RR_i$ by \eqref{eq:rr}.}
\algline{4}{\quad \textbf{if} $\rankval{1}\ge\Prop_i$ \textbf{then} set $\tau_i\gets\RR_i$.}
\algline{5}{\quad \textbf{else} set $\displaystyle\tau_i\gets\max\left\{\RR_i,\min_{2\le h\le m}\frac{h\Prop_i-V_i([h])}{h-1}\right\}$.}
\algline{6}{Set $c^*\gets\bot$.}
\algline{7}{\textbf{for each} $c\in\mathcal C$ in lexicographic order \textbf{do}}
\algline{8}{\quad Compute $u_i(c)$ for every player by \eqref{eq:model}.}
\algline{9}{\quad \textbf{if} some $u_i(c)<\tau_i$ \textbf{then continue} to the next outcome.}
\algline{10}{\quad \textbf{if} $c^*=\bot$ \textbf{then} set $c^*\gets c$.}
\algline{11}{\quad \textbf{else if} $W(c)>W(c^*)$ \textbf{then} set $c^*\gets c$.}
\algline{12}{\textbf{return} $c^*$.}
\smallskip\hrule\medskip

\begin{example}[Running Algorithm~\ref{alg:main} on Example~\ref{ex:loss}]\label{ex:run}
Number the alternatives on each issue in the order given. Both players have maxima $6,2,2,2,2$. The ratios in \eqref{eq:cut} are $6,11/2,16/3,21/4$. Line~\ref{line:5} gives $\tau_i=\max\{4,21/4\}=21/4$. There are $3\cdot2^4=48$ outcomes. If player 1 gets $r$ of the last four issues, those issues contribute $(2r,8-2r)$. Add the first pair and require both totals to be at least $21/4$.
\par\smallskip\begingroup\centering\small
\begin{tabular}{@{}lcccl@{}}
\toprule
First issue & Eligible $r$ & First eligible tuple & Utilities & Action\\
\midrule
$(6,0)$ & $0,1$ & $(1,1,2,2,2)$ & $(8,6)$ & Store, welfare $14$\\
$(0,6)$ & $3,4$ & $(2,1,1,1,1)$ & $(8,6)$ & Keep earlier tie\\
$(4,4)$ & $1,2,3$ & $(3,1,1,1,2)$ & $(10,6)$ & Replace, welfare $16$\\
\bottomrule
\end{tabular}
\par\endgroup\smallskip
In the last row, $4+2r\ge21/4$ and $12-2r\ge21/4$ require $1\le r\le3$ for integer $r$. The first eligible tuple therefore puts three 1s and then a 2 on those four issues.
Welfare is constant within each row by \eqref{eq:welfare}. Line~\ref{line:11} keeps the first maximizer. The algorithm returns $(3,1,1,1,2)$. The outcome with utilities $(4,12)$ fails line~\ref{line:9} since $4<21/4$.
\end{example}

\paragraph{Running time.}
Counting each exact arithmetic operation and comparison as one step, the maxima take $O(n\sum_t k_t)$ steps. Sorting, prefix sums and targets take $O(nm\log(m+1))$. Each tuple needs $O(nm)$ steps, for $O(nm\prod_t k_t)$ over the scan. Two alternatives per issue already give $2^m$ tuples.
\newpage
\section{Why the targets can be met together}\label{sec:partition}
Lemma~\ref{lem:target} ensures fairness for every outcome passing line~\ref{line:9}. Since players may favor incompatible choices, we still need one outcome that passes for everyone. Algorithm~\ref{alg:main} visits every tuple, so we may use any construction to prove this.

Give players turns to choose issues. On turn $j$, player $i$ can secure at least $\rankval{j}$. Only $j-1$ issues can be gone, so at least one of the player's top $j$ remains. Different players can rank the issues differently. We assign turn \emph{numbers} first and choose the actual issues later.

\paragraph{Assigning the turns.}
Initially all players wait and all turn numbers, also called ranks, are available in $S=[m]$. Each player $i$ will receive a set $B_i$ of ranks. We seek $V_i(B_i)\ge\tau_i$ in the notation of \eqref{eq:values}.

\restart
\step{Take the first rank of each block}
With $n'$ players waiting, list $S$ as $s_1<\cdots<s_{|S|}$ and form consecutive blocks of size $n'$, keeping any shorter last block. The first rank has the highest value in its block for every player by \eqref{eq:sort}. Let $L$ be the set of first ranks, in increasing order,
\begin{align}
 L&=\{s_{(j-1)n'+1}: j\in[m],\ (j-1)n'+1\le |S|\}.\label{eq:scan}
\end{align}
For $S=\varnothing$ this gives $L=\varnothing$. For $n'=1$ give the last player $S=L$ and stop.

\step{Assign the shortest successful prefix}
Test the prefixes of $L$ in order of length, starting with the empty set. A prefix $D$ succeeds if $V_i(D)\ge\tau_i$ for some waiting $i$. At the first success choose the least such $i$, set $B_i=D$, remove $i$ and replace $S$ by $S\setminus D$. Repeat. If no prefix succeeds, the construction fails. We must rule this out, even after an empty assignment to a player with target zero.

\begin{example}[Continuing Example~\ref{ex:target}]\label{ex:turns}
With ties resolved in the order A, B, C, both prefix searches stop after two ranks since $21<22\le21+15$.
\par\smallskip\begingroup\centering
\small
\begin{tabular}{@{}llcl@{}}
\toprule
Player & Available ranks in blocks & Assigned ranks & Value\\
\midrule
A & $(\mathbf1,2,3)\ (\mathbf4,5,6)\ (\mathbf7,8)$ & $1,4$ & $21+15=36$\\
B & $(\mathbf2,3)\ (\mathbf5,6)\ (\mathbf7,8)$ & $2,5$ & $21+15=36$\\
C & $(\mathbf3)\ (\mathbf6)\ (\mathbf7)\ (\mathbf8)$ & $3,6,7,8$ & $15+3\cdot6=33$\\
\bottomrule
\end{tabular}
\par\endgroup\smallskip
Bold ranks form $L$. The last ranks assigned to A and B are $4$ and $5$. C values each pair at $36>35$ and takes the rest without a prefix search.
\end{example}

\begin{lemma}\label{lem:later}
After a nonempty prefix is assigned, each subsequent successful prefix search ends at a strictly larger rank than the preceding one.
\end{lemma}
\begin{proof}
Compare two consecutive searches. Before the old stopping point the second ranks now come first. They cannot reach a target the old first ranks missed.

\restart
\step{Identify the failed test}
Suppose $b\ge2$ players waited when a nonempty $D$ ending at $\ell$ was assigned. By \eqref{eq:scan}, exactly $|D|-1$ full blocks precede $\ell$. Their first ranks form the preceding prefix, empty if $|D|=1$. Since the prefix was shortest, for each $i$ then waiting we have
\begin{align}
 V_i(D\setminus\{\ell\})&<\tau_i.\label{eq:short}
\end{align}

\step{Compare the new blocks}
Removing $D$ leaves exactly $b-1$ ranks in each of those blocks. This is the new block size, so no rank from a later block moves into them. Their new first ranks are worth at most the old ones by \eqref{eq:sort}. For each remaining player their sum is below target by \eqref{eq:short}. By nonnegativity the same holds for every shorter prefix, including the empty one. Since $\ell$ is gone, the next success must include a rank above $\ell$. Repeat for each successful search.
\end{proof}
\newpage
\subsection*{Two bounds for a waiting player}
Fix a player $i$ who is still waiting. Measure the \emph{cost} of an assignment to another player by the value to $i$ of the ranks removed. In Example~\ref{ex:turns} the cost to C of A's assignment is $36$. All comparisons below concern stages actually reached.

\begin{claim}\label{cl:round}
At every such stage, the set $L$ of first ranks meets player $i$'s RRS.
\end{claim}
\begin{proof}
Track how many early ranks remain. Every time a player leaves, each full block loses at most one rank and the block size decreases by one.

\restart
\step{Count the ranks still available}
Fix $1\le j\le p$, where $p$ is as in Definition~\ref{def:rrs}. Initially all $jn$ ranks of $[jn]$ are available. Suppose at least $jb$ of them remain with $b>1$ players waiting. Then the first $j$ blocks are full and lie in $[jn]$. Each loses at most its first rank by \eqref{eq:scan}. These blocks alone retain at least $jb-j=j(b-1)$ ranks.

By induction, with $n'$ players still waiting the first $jn$ ranks contain at least $jn'$ available ranks. In the ordered set $S$ this means
\begin{align}
 s_{jn'}&\le jn\qquad(1\le j\le p).\label{eq:position}
\end{align}

\step{Compare first and last ranks}
The first rank in block $j$ is $s_{(j-1)n'+1}$ and the last is $s_{jn'}$. Use \eqref{eq:sort} and \eqref{eq:position} to compare both with the original rank $jn$. The other first ranks contribute nonnegative value. Thus by \eqref{eq:values}, \eqref{eq:scan} and \eqref{eq:rr},
\begin{align}
 V_i(L)&\ge\sum_{j=1}^p\rankval{s_{(j-1)n'+1}}
 \ge\sum_{j=1}^p\rankval{s_{jn'}}
 \ge\sum_{j=1}^p\rankval{jn}=\RR_i.\label{eq:round}
\end{align}
If $p=0$ all three sums vanish, so the same conclusion holds.
\end{proof}

\begin{claim}\label{cl:price}
Suppose $\tau_i>\RR_i$. If a prefix $D$ assigned with $b$ players waiting costs more than $\Prop_i$, its last rank $\ell$ satisfies
\begin{align}
 (b-1)\rankval{\ell}&<b\delta_i.\label{eq:price}
\end{align}
\end{claim}
\begin{proof}
Every rank left in a preceding block is worth at least the last assigned value. We bound the total of all these blocks and the last rank by comparing them with the original sorted list.

\restart
\step{Count the ranks preceding the last one}
Length one must fail \eqref{eq:target}, since otherwise $\tau_i=\RR_i$. Thus $\rankval{1}<\Prop_i<V_i(D)$, so $D$ has at least two ranks. Put $k=|D|-1\ge1$. By \eqref{eq:scan}, exactly $k$ full blocks precede $\ell$. Each contributes one rank to $D$. The other $k(b-1)$ ranks are all worth at least $\rankval{\ell}$ by \eqref{eq:sort}.

\step{Bound the value of these blocks together with $\ell$}
The $bk+1$ ranks can have gaps. Their $j$-th smallest rank is at least $j$, so their total value is at most $V_i([bk+1])$ by \eqref{eq:sort}. Because $\tau_i>\RR_i$, the minimum in \eqref{eq:cut} equals $\tau_i$. It is at most the ratio for $h=bk+1$, where $2\le bk+1\le m$. To bound the prefix sum, multiply by $bk>0$ and use \eqref{eq:range},
\begin{align}
 bk\tau_i&\le(bk+1)\Prop_i-V_i([bk+1]),\notag\\
 V_i([bk+1])&\le\Prop_i+bk(\Prop_i-\tau_i)=\Prop_i+bk\delta_i.\label{eq:cap}
\end{align}
The same ranks consist of $D$ and the $k(b-1)$ other ranks counted above. By \eqref{eq:cap},
\begin{align*}
 \Prop_i+k(b-1)\rankval{\ell}
 &<V_i(D)+k(b-1)\rankval{\ell}\\
 &\le V_i([bk+1])\le\Prop_i+bk\delta_i.
\end{align*}
Subtract $\Prop_i$ and divide by $k>0$. This gives \eqref{eq:price} and eliminates $k$.
\end{proof}
\newpage
\subsection*{Completing the turn assignment}
\begin{lemma}\label{lem:partition}
The construction produces turn sets $B_i$ that are disjoint, cover $[m]$ and satisfy $V_i(B_i)\ge\tau_i$ for every $i$.
\end{lemma}
\begin{proof}
For a player who needs more than the round robin share, we show that the remaining value per waiting player reaches the target. The first assignment above the proportional share limits the cost of every later assignment. This leaves enough value even if several assignments are expensive.

\restart
\step{Reduce the problem to a bound on the remaining value}
Fix any stage reached, with $n'\ge1$ players waiting, and any one of them, $i$. We want $V_i(L)\ge\tau_i$. If $\tau_i=\RR_i$, Claim~\ref{cl:round} gives this by \eqref{eq:round}. For the rest of the estimate suppose $\tau_i>\RR_i$.

Each block in \eqref{eq:scan} has at most $n'$ ranks. Its largest value is the first and is nonnegative. Even for a shorter last block, $n'$ copies of that value cover the entire block. Summing over the blocks gives
\begin{align}
 V_i(S)&\le n'V_i(L).\label{eq:blocksum}
\end{align}
Since $n'>0$, it suffices to prove $V_i(S)\ge n'\tau_i$.

\step{Locate the first assignment costing more than one share}
The initial value is $n\Prop_i$ by \eqref{eq:values}. Each assignment removes one player and exactly the ranks assigned, so no cost is counted twice.

\par\smallskip\noindent\underline{Case 1. Every earlier assignment costs at most $\Prop_i$.}
There were $n-n'$ assignments, including any empty ones. By \eqref{eq:range},
\begin{align*}
 V_i(S)&\ge n\Prop_i-(n-n')\Prop_i=n'\Prop_i\ge n'\tau_i.
\end{align*}

\noindent\underline{Case 2. Some earlier assignment costs more than $\Prop_i$.}
Let $D$ be the first, ending at $\ell$, and let $b$ be the number waiting just before it. Then $b>n'$. The preceding $n-b$ assignments each cost at most $\Prop_i$. By \eqref{eq:range}, the value just before $D$ was at least
\begin{align}
 n\Prop_i-(n-b)\Prop_i&=b\Prop_i=b\tau_i+b\delta_i.\label{eq:before}
\end{align}
Thus $b\delta_i$ is available to cover costs above $\tau_i$ per assignment.

\step{Bound all costs from that point on}
To finish Case 2, recall that $i$ was waiting throughout. Beginning with $D$, exactly $b-n'$ assignments have been made. By Lemma~\ref{lem:later}, their last ranks are at least $\ell$. Each prefix without its last rank cost less than $\tau_i$ by \eqref{eq:short}. The last rank adds at most $\rankval{\ell}$ by \eqref{eq:sort}.

Since $n'\ge1$, there are at most $b-1$ such additions. By nonnegativity and Claim~\ref{cl:price} applied to $D$ in \eqref{eq:price}, their sum is less than $b\delta_i$. Subtract the costs from the lower bound in \eqref{eq:before},
\begin{align*}
 V_i(S)&\ge b\tau_i+b\delta_i-(b-n')(\tau_i+\rankval{\ell})\\
 &=n'\tau_i+b\delta_i-(b-n')\rankval{\ell}\\
 &\ge n'\tau_i+b\delta_i-(b-1)\rankval{\ell}>n'\tau_i.
\end{align*}
This completes Case 2. Only the current stage matters now.

\step{Rule out failure}
In both cases \eqref{eq:blocksum} gives $V_i(L)\ge V_i(S)/n'\ge\tau_i$. Together with the RRS case this holds for every waiting player. Thus the full prefix succeeds and a shortest successful prefix exists. Its recipient meets the target by construction. Even an empty assignment removes a player. The last player receives $S=L$ and meets the target as well. No ranks are reused or left over.
\end{proof}
\newpage
\begin{remark}[Checking the bound in Example~\ref{ex:turns}]
For player $i=\mathrm{C}$, A's pair of ranks $1,4$ is worth $36>35$. At this point $b=3$, $k=1$ and $\ell=4$. The four ranks counted in the proof have values $21,21,15,15$. Their sum is $72$. With $\delta_i=35-22=13$ by \eqref{eq:range}, the count in Claim~\ref{cl:price} and \eqref{eq:cap} give
\begin{align*}
 35+2\cdot15 &< 36+2\cdot15\le 72\le 35+3\cdot13.
\end{align*}
Thus \eqref{eq:price} reads $2\cdot15<3\cdot13$. The next prefix ends at rank $5$, also worth $15$. By \eqref{eq:short}, each pair costs less than $22+15=37$. More than $105-2\cdot37=31$ remains for C, who needs $22$ and gets $33$.
\end{remark}
\section{Correctness of Algorithm~\ref{alg:main}}\label{sec:result}
\begin{theorem}\label{thm:main}
Algorithm~\ref{alg:main} terminates on every instance and returns the first eligible welfare maximizer in lexicographic order. Its output satisfies Prop1, RRS, and PO.
\end{theorem}
\begin{proof}
We use the turns to show that the scan encounters an eligible outcome. We then prove that each update keeps the earliest eligible maximizer so far. Any Pareto improvement would be eligible and have higher welfare.

\restart
\step{Check the targets and termination}
Lines~\ref{line:1}--\ref{line:5} compute exactly the targets of Definition~\ref{def:target} by \eqref{eq:cut} and the length-one test in \eqref{eq:target}. Line~\ref{line:5} is reached only if $m\ge2$, and each denominator is positive. The loops visit $n$ players and $\prod_{t\in T}k_t$ outcomes, respectively, by Definition~\ref{def:pdm}. Line~\ref{line:11} evaluates $W(c^*)$ only after a tuple has been stored. It remains to rule out returning $\bot$.

\step{Show that some outcome passes line~\ref{line:9}}\label{step:witness}
Take the disjoint turn sets from Lemma~\ref{lem:partition}. On each turn $j=1,\ldots,m$, the unique $i$ with $j\in B_i$ chooses an unresolved issue $t$ maximizing $\umax{t}$ and selects $\amax{t}$ by \eqref{eq:max}. Only $j-1$ issues have been resolved. At least one of that player's top $j$ issues remains, so this turn gives at least $\rankval{j}$ by \eqref{eq:sort}.

The $m$ turns resolve all issues and define a single outcome $c$. Other players' turns contribute nonnegative utility. Thus for each $i$, by \eqref{eq:model}, \eqref{eq:values} and Lemma~\ref{lem:partition},
\begin{align}
 u_i(c)&\ge\sum_{j\in B_i}\rankval{j}=V_i(B_i)\ge\tau_i.\label{eq:met}
\end{align}
For $B_i=\varnothing$, $V_i(B_i)=0$, so \eqref{eq:met} and \eqref{eq:range} force $\tau_i=0$. Thus $c\in\mathcal F$ by \eqref{eq:met} and \eqref{eq:feasible}. Line~\ref{line:7} visits every tuple, including $c$. The algorithm need not know which turns produced it.

\step{Track the stored outcome}\label{step:invariant}
After any number of iterations of line~\ref{line:7}, $c^*$ is $\bot$ if no eligible outcome has been seen. Otherwise it is the first eligible outcome of greatest welfare seen so far. Line~\ref{line:6} establishes the claim before any tuple is visited. Assume it holds before the next tuple. Line~\ref{line:8} computes its utilities. If line~\ref{line:9} skips it, the eligible tuples seen so far have not changed. For an eligible tuple, line~\ref{line:10} stores it if it is the first. Otherwise line~\ref{line:11} compares its welfare with the previous maximum. A strict increase makes it the unique new maximizer. A tie or decrease preserves the earlier maximizer. This completes the induction.

After the last iteration, Step~\ref{step:witness} rules out $\bot$. Since line~\ref{line:7} uses lexicographic order, line~\ref{line:12} returns the first maximizer of \eqref{eq:welfare} over \eqref{eq:feasible}. In particular, $u_i(c^*)\ge\tau_i$ for every $i$. Lemma~\ref{lem:target} gives Prop1 and RRS.

\step{Prove global Pareto optimality}
If $c'\in\mathcal C$ improved on $c^*$, Definition~\ref{def:po} would give $u_i(c')\ge u_i(c^*)\ge\tau_i$ for every $i$, with the first inequality strict for at least one player. Thus $c'\in\mathcal F$ by \eqref{eq:feasible}. Each difference is nonnegative and at least one is positive. By \eqref{eq:welfare},
\begin{align*}
 W(c')-W(c^*)&=\sum_{i\in N}\bigl(u_i(c')-u_i(c^*)\bigr)>0.
\end{align*}
This contradicts Step~\ref{step:invariant}. The returned outcome is therefore PO among all outcomes.
\end{proof}
\newpage
\section{Why the target is best possible}\label{sec:sharp}

\begin{proposition}\label{prop:sharp}
Fix $n$ and the issue maxima for player $i$. For $\lambda\ge0$, the condition $u_i(c)\ge\lambda$ guarantees Prop1 and RRS for $i$ in every instance with these data exactly when $\lambda\ge\tau_i$.
\end{proposition}
\begin{proof}
Lemma~\ref{lem:target} gives sufficiency. For any smaller bound, we cap every gain by subtracting the same amount from each maximum, stopping at zero.

\restart
\step{Limit the gain on each issue}
Fix $0\le\lambda<\tau_i$. The sum bound \eqref{eq:gains} holds at any total. At $\lambda$, dividing by $h>0$ and taking the best prefix bounds the largest gain from below by
\begin{align}
 \gamma&=\max_{1\le h\le m}\frac{V_i([h])-\lambda}{h}.\label{eq:gain}
\end{align}
Since $V_i([m])\ge\Prop_i\ge\tau_i>\lambda$ by \eqref{eq:values} and \eqref{eq:range}, the term at $m$ is positive. On the issue of rank $j$, give $i$ two alternatives worth
\begin{align}
 \max\{\rankval{j}-\gamma,0\}\qquad\text{and}\qquad\rankval{j}.\label{eq:pair}
\end{align}
As $\gamma>0$, the maximum is unchanged. Give all other players zero. Let $c$ choose the first alternative everywhere. Each change gains at most $\gamma$ by \eqref{eq:pair}.

\step{Check the total}
By \eqref{eq:sort}, positive differences come first. The prefix sum increases while they last, then cannot increase. If none are positive, use the empty prefix. By \eqref{eq:gain}, each nonempty prefix has $V_i([h])-h\gamma\le\lambda$, with equality at a maximizing $h$. The empty sum is $0\le\lambda$. Hence
\begin{align}
 u_i(c)&=\sum_{j=1}^m\max\{\rankval{j}-\gamma,0\}
 =\max_{0\le h\le m}\bigl(V_i([h])-h\gamma\bigr)=\lambda.\label{eq:realized}
\end{align}

\step{Show that a requirement fails}

\par\noindent\underline{Case 1. $\lambda<\RR_i$.} RRS fails by \eqref{eq:realized} and Definition~\ref{def:rrs}.

\noindent\underline{Case 2. $\RR_i\le\lambda<\tau_i$.} Every $h\in[m]$ fails \eqref{eq:target} at $\lambda$ by the definition of $\tau_i$. Subtract $h\lambda$ and divide by $h>0$ to get
\begin{align*}
 V_i([h])-\lambda &<h(\Prop_i-\lambda),\qquad
 \frac{V_i([h])-\lambda}{h}<\Prop_i-\lambda.
\end{align*}
Apply this at a maximizing $h$ in \eqref{eq:gain}. By \eqref{eq:pair} and \eqref{eq:realized}, every change gives at most $\lambda+\gamma<\Prop_i$. Thus \eqref{eq:prop} fails, proving necessity.
\end{proof}
\begin{remark}[Example~\ref{ex:loss}]
At $\lambda=4$, every ratio in \eqref{eq:gain} is $(6+2(h-1)-4)/h=2$. The first values in \eqref{eq:pair} are $4,0,0,0,0$. Even the best change gives $4+2=6<7$.
\end{remark}
\begingroup\small
\setlength{\parskip}{0pt}
\endgroup
\clearpage
\appendix
\section{Formal verification in Lean}\label{app:lean}

The file \code{anc/Fair.lean} formalizes Theorem~\ref{thm:main} in Lean 4.19.0 with mathlib v4.19.0. The key guarantee concerns the outcome actually returned by Algorithm~\ref{alg:main}. The proof also checks which outcome wins when several eligible outcomes have the same welfare.

\paragraph{What Lean checks.}
In the \code{Fair} namespace, \code{u} is the utility table from Definition~\ref{def:pdm}, and \code{Outcome A} is the type of tuples choosing one alternative per issue. The players, issues and alternatives on each issue form finite nonempty sets. Here is the statement from the source, with the proof body omitted.

\par\medskip\hrule\smallskip
\begingroup\small\ttfamily\raggedright\setlength{\parskip}{0pt}
\noindent\hspace*{0.0em}theorem algorithm\_correct (hu : $\forall$ i t a, 0 $\le$ u i t a)\par
\noindent\hspace*{2.08em}(order : List (Outcome A)) (complete : $\forall$ c, c $\in$ order) :\par
\noindent\hspace*{2.08em}$\exists$ c, algorithm u order = some c $\land$ eligibleOutcome u c $\land$\par
\noindent\hspace*{3.12em}($\forall$ b, eligibleOutcome u b $\to$ welfare u b $\le$ welfare u c) $\land$\par
\noindent\hspace*{3.12em}($\exists$ left right, order = left ++ c :: right $\land$\par
\noindent\hspace*{4.16em}$\forall$ b $\in$ left, eligibleOutcome u b $\to$ welfare u b $<$ welfare u c) $\land$\par
\noindent\hspace*{3.12em}PROP1 u c $\land$ MeetsRRS u c $\land$ PO u c\par
\endgroup
\smallskip\hrule\medskip

\noindent The hypothesis \code{hu} requires nonnegative utilities. The list \code{order} must contain every outcome. The equation with \code{some c} means the scan succeeds and returns $c$. The next two clauses say that $c$ meets all targets and maximizes welfare among eligible outcomes.

The split into \code{left}, $c$ and \code{right} explains the tie rule. Every eligible outcome in \code{left} has strictly lower welfare. Thus $c$ is the first maximizer in the supplied order. Taking the lexicographic order gives exactly the rule in the paper. The last line states all three guarantees for this same $c$.

\par\medskip
\begingroup\small\centering
\renewcommand{\arraystretch}{1.19}
\begin{tabular*}{\linewidth}{@{\extracolsep{\fill}}lll@{}}
\toprule
Part of the paper & What the proof establishes & Lean declaration in \code{Fair}\\
\midrule
Lines~\ref{line:1}--\ref{line:5} & The prefix calculation gives the target & \code{computeTarget\_eq}\\
Lemma~\ref{lem:target} & One issue suffices for Prop1 & \code{sum\_repairs}\\
Lemma~\ref{lem:partition} & The turns cover every target & \code{allocate}\\
Theorem~\ref{thm:main}, Step~\ref{step:witness} & One outcome meets all targets & \code{attainable}\\
Lines~\ref{line:6}--\ref{line:12} & The scan keeps the first maximizer & \code{scan\_spec}\\
Theorem~\ref{thm:main} & The output is globally Pareto optimal & \code{welfare\_po}\\
Proposition~\ref{prop:sharp} & Each target is the least sufficient one & \code{certified\_targets}\\
\bottomrule
\end{tabular*}
\par\endgroup

\paragraph{Reproducing the check.}
With Git and elan installed, unpack the source archive and run the following commands from its root.
\begin{verbatim}
cd anc
lake update
lake exe cache get
lake env lean -DwarningAsError=true Fair.lean
\end{verbatim}
\noindent The file runs \code{\#print axioms Fair.algorithm\_correct} to list the axioms used in the proof. Lean reports only \code{propext}, \code{Classical.choice} and \code{Quot.sound}. The file \code{verification.txt} records the full run. The independent run in \code{main-only.txt} omits the proof of Proposition~\ref{prop:sharp} and still verifies Theorem~\ref{thm:main}.

\par\medskip\noindent\textbf{Scope.}
Lean checks the scan for any complete list. Generating that list, the running time analysis and the separate Python implementation are outside the formalization.

\par\medskip
\noindent\textbf{AI disclosure and author responsibility.}\enspace
I used OpenAI's ChatGPT to help develop the mathematical argument, write the Lean formalization, and draft and edit this manuscript. I have personally reviewed the manuscript and take full responsibility for its contents.

\end{document}